\documentclass[11pt,a4paper]{article}

\usepackage[utf8]{inputenc}
\usepackage[T1]{fontenc}
\usepackage[margin=2.5cm]{geometry}
\usepackage{amsmath,amssymb,amsthm}
\usepackage{graphicx}
\usepackage{listings}

\usepackage{graphicx}%
\usepackage{multirow}%
\usepackage{amsmath,amssymb,amsfonts}%
\usepackage{amsthm}%
\usepackage{mathrsfs}%
\usepackage[title]{appendix}%
\usepackage{xcolor}%
\usepackage{textcomp}%
\usepackage{manyfoot}%
\usepackage{booktabs}%
\usepackage{algorithm}%
\usepackage{algorithmicx}%
\usepackage{algpseudocode}%
\usepackage{listings}%
\usepackage{comment}
\usepackage{xspace}
\usepackage[inline]{enumitem}
\usepackage{soul}

\theoremstyle{definition}

\theoremstyle{remark}

\lstdefinelanguage{SSR}{
mathescape=true,
texcl=false,
morekeywords=[1]{From, Section, Module, End, Require, Import, Export, Defensive, Function, Variable, Variables, Parameter, Parameters, Axiom, Hypothesis, Hypotheses, Notation, Local, Tactic, Reserved, Scope, Open, Close, Bind, Delimit, Definition, Let, Ltac, Fixpoint, CoFixpoint, Add, Morphism, Relation, Implicit, Arguments, Set, Unset, Contextual, Strict, Prenex, Implicits, Inductive, CoInductive, Record, Structure, Canonical, Coercion, Theorem, Lemma, Corollary, Proposition, Fact, Remark, Example, Proof, Goal, Save, Qed, Defined, Hint, Resolve, Rewrite, View, Search, Show, Print, Printing, All, Graph, Projections, inside, outside, Locate, Maximal},
morekeywords=[2]{forall, exists, exists2, fun, fix, cofix, struct, match, with, end, as, in, return, let, if, is, then, else, for, of, nosimpl},
morekeywords=[3]{Type, Prop},
morekeywords=[4]{pose, set, move, case, elim, apply, clear, hnf, intro, intros, generalize, rename, pattern, after, destruct, induction, using, refine, inversion, injection, rewrite, congr, unlock, compute, ring, field, replace, fold, unfold, change, cutrewrite, simpl, have, gen, generally, suff, wlog, suffices, without, loss, nat_norm, assert, cut, trivial, revert, bool_congr, nat_congr, abstract, symmetry, transitivity, auto, split, left, right, autorewrite},
morekeywords=[5]{by, done, exact, reflexivity, tauto, romega, omega, assumption, solve, contradiction, discriminate},
morekeywords=[6]{do, last, first, try, idtac, repeat},
literate={isn't }{{{\ttfamily\color{dkgreen} isn't }}}1,
showstringspaces=false,
morestring=[b]",
morestring=[d]',
tabsize=2,
extendedchars=true,
sensitive=true,
breaklines=true,
basicstyle=\ttfamily,
captionpos=b,
columns=[l]fullflexible,
identifierstyle={\ttfamily\color{black}},
keywordstyle=[1]{\ttfamily\color{dkviolet}},
keywordstyle=[2]{\ttfamily\color{dkgreen}},
keywordstyle=[3]{\ttfamily\color{lightblue}},
keywordstyle=[4]{\ttfamily\color{dkblue}},
keywordstyle=[5]{\ttfamily\color{red}},
keywordstyle=[6]{\ttfamily\color{dkpink}},
stringstyle=\ttfamily,
commentstyle=\rmfamily,
}

\usepackage{hyperref}

\definecolor{dkblue}{rgb}{0,0.1,0.5}
\definecolor{lightblue}{rgb}{0,0.5,0.5}
\definecolor{dkgreen}{rgb}{0,0.4,0}
\definecolor{dk2green}{rgb}{0.4,0,0}
\definecolor{dkviolet}{HTML}{932191}
\definecolor{dkpink}{rgb}{1.2,0,1.6}
\definecolor{iden}{HTML}{0332FF}
\definecolor{comment}{HTML}{B12122}

\let\C=\lstinline

\newcommand{\CM}[1]{\text{\texttt{#1}}}

\usepackage{etoolbox}

\newcommand{\VSet}{\cal V}
\newcommand{\FSet}{\cal F}
\newcommand{\CSet}{{\Pi}_{\text C}}

\newcommand{\defs}{\triangleq}

\newif\ifcomments
\commentstrue 

\newcommand{\setlog}{$\{log\}$\xspace}
\newcommand{\Coq}{\textsc{Coq}\xspace}

\title{Towards the Formal Correctness of \setlog's Constraint Rewriting System in \Coq{}}

\author{Ricardo D. Katz\thanks{CIFASIS-CONICET, Bv. 27 de Febrero 210 bis, Rosario, Argentina. \texttt{katz@cifasis-conicet.gov.ar}}
  \and
  Maximiliano Cristi\'a\thanks{Universidad Nacional de Rosario and CIFASIS, Bv. 27 de Febrero 210 bis, Rosario, Argentina. \texttt{cristia@cifasis-conicet.gov.ar}}
}

\date{}

\usepackage{url}

\hypersetup{
  colorlinks=true,
  linkcolor=blue,
  citecolor=blue,
  urlcolor=blue
}

\begin{document}

\maketitle

\begin{abstract}
Automated decision procedures and constraint solvers are critical components in formal verification pipelines, making the mathematical guarantee of their own correctness essential.
In this paper, we present a mechanized formalization in \Coq of the base constraint rewriting system of \setlog (pronounced setlog), a Constraint Logic Programming language and solver where sets are first-class entities.
Building upon and refining prior formalization efforts to more faithfully reflect the operational semantics of the actual solver, we formally prove the soundness and partial correctness of \setlog's set-unification rules.
The resulting open-source \Coq development comprises over 23,600 lines of  code, marking a non-trivial step toward the complete formal verification of \setlog.
\end{abstract}

\section{Introduction}\label{sec1}

Automated decision procedures, including Satisfiability Modulo Theories (SMT) solvers and constraint solvers, have become key components in formal methods and formal verification.
These systems are used in critical domains---such as avionics~\cite{DBLP:conf/zum/MammarL23}, automotive software~\cite{DBLP:conf/zum/BombardaBGPS25}, and cryptography~\cite{DBLP:conf/ccs/BhargavanHKSS25}---to automatically verify the correctness of safety-critical programs.
However, modern solvers are large, highly optimized, and complex pieces of software, typically encompassing at least thousands of lines of code~\cite{shah2026sundancesimplesmtsolver}.
Due to this, solvers themselves may contain bugs, sometimes yielding unsound results that can compromise the integrity of the entire verification pipeline~\cite{DBLP:journals/pacmpl/ParkWZS21}. 
Consequently, ensuring the correctness of these tools through formal verification should be considered.

There are two primary paradigms: the formal verification of the solver's algorithmic correctness inside a proof assistant~\cite{DBLP:conf/cpp/SchlichtkrullBT19,
DBLP:conf/wflp/Dubois20,
DBLP:conf/fm/CarlierDG12,
DBLP:journals/tcs/Maric10},
and the verification of proof certificates (proof logging) generated by the solver~\cite{DBLP:conf/cp/FlippoSBPD26,
DBLP:journals/jair/BogaertsGMN23,
DBLP:conf/fmcad/AdameBBDGKMMNOR26,
DBLP:journals/acta/ColtellacciABDM26}.
The first paradigm involves proving the solver's full algorithmic correctness inside an interactive proof assistant like Coq or Lean.
This approach provides the highest level of assurance, as it establishes a mathematical guarantee that the solver's logic is fundamentally correct and will never produce a wrong answer.
In the second paradigm, instead of certifying the solver itself, the solver is modified to output an independent proof certificate (such as a DRAT proof in SAT or an LFSC trace in SMT) for every decision it makes.
A separate, much simpler, and formally verified proof checker then validates this certificate.
While this approach accommodates complex optimization strategies, it shifts the verification effort to the standalone checker and requires the solver to successfully generate detailed proof certificates for every execution path.

In this paper we apply the first paradigm to the verification of a fragment of the \setlog (read as `setlog') constraint solver.
\setlog is a Constraint Logic Programming (CLP) language extending CLP with sets and set operations and linear integer arithmetic.
In this way, \setlog can encode set-based specifications such as those written in B and Z.
In fact, \setlog has been used to verify set-based state machines whose state space is given in terms of sets, binary relations (given as sets of ordered pairs), partial functions (given as binary relations), and so on~\cite{DBLP:conf/birthday/CristiaR24,
DBLP:journals/jar/CristiaLL23,
DBLP:conf/csfw/CapozuccaCHK24}.

Our work departs from Dubois and Weppe's \Coq{} formalization \cite{DuboisWeppe} of the term and constraint algebra, alongside some of \setlog's rewriting rules.
However, we introduce some modifications to their work in order to have a formalization closer to the actual constraint solver.
In this way, we obtain a more faithful representation, which means that the proof of correctness presented here gives more guarantees about the correctness of the solver itself.

The \setlog fragment considered in this paper is the same considered by Dubois and Weppe, which in turn is part of the first constraint solver proposed by Dovier et al.~\cite{dovier2000sets}.
This fragment comprises:
(a) finite, unbounded, underspecified, hybrid sets constructed from the empty set and a so-called \emph{extensional set constructor};
(b) primitive constraints built from $=$ (set equality), $\in$, $\mathbf{set}$, $\neq$ and $\notin$;
(c) conjunctions of primitive constraints; and 
(d) rewrite rules that can decide the satisfiability of formulas. 
Although the current version of \setlog features a significantly more expressive and powerful constraint solver~\cite{DBLP:journals/tplp/CristiaCR25}, the considered fragment is at the base of the current solving algorithm and of many decision procedures proposed for set theory~\cite{DBLP:series/mcs/CantoneOP01}.
In particular, this fragment deals with \emph{set unification}, the cornerstone of \setlog solving capabilities.
Indeed, set unification provides the operational (recursive) definition of finite set equality.
Hence, the present work should be seen as one more step towards \setlog's full formal verification.

Therefore, we make the following contributions:
\begin{enumerate}
\item[-] Decidability of term equivalence.
We formalize the semantic interpretation of set terms modulo the extensional axioms of absorption and left-commutativity.
Then, we prove that this term equivalence relation is decidable.
\item[-] Formalization of sort completeness.
We formalize a procedure that computes implicit type/sort information embedded within the constraint structure.
Afterwards, we formally demonstrate that this information is preserved under the rewriting relation. Moreover, we prove that adding this information does not alter the satisfiability of a constraint.
\item[-] Satisfiability of solved form.
The solver terminates whenever the current constraint cannot be further rewritten.
In turn this happens when the constraint has a particular syntactic form, called \emph{solved form}, or when it is the constraint interpreted as \emph{false}.
Hence, we first prove that any constraint in solved form is satisfiable. 
\item[-] Equisatisfiability and soundness. 
We formally demonstrate the soundness of the rewriting process.
Moreover, we prove that if a satisfiable constraint is not in solved form, it is possible to further rewrite it preserving its satisfiability.
This means that the result of the solver is satisfiable if and only if the returned constraint is different from \emph{false}.
\end{enumerate}

The \Coq project formalizing these contributions can be found on GitHub at \url{https://github.com/rdkatz/Coq-Log}. This project is divided into 11 files, comprising a total of 24,570 lines: 23,623 lines of active code (890 lines of definitions, 1,109 lines of lemma and theorem statements, and 21,624 lines of proofs), 277 comment lines, and 670 blank lines. Overall, it contains 420 lemmas and 4 theorems, with no admitted results.

The remainder of this paper is organized as follows.
Section~\ref{SectionBackground} introduces \setlog and the revised term and constraint algebra formalization. 
Section~\ref{Sec_Inter} outlines the semantic interpretation of set terms and the proof of decidability for term equivalence.
Section~\ref{Sec_Sat} presents the proof showing that solved forms are satisfiable. 
Section~\ref{Sec_correct}  details the main semantic correctness theorems, including soundness and satisfiability preservation.
Finally, Section~\ref{sec13} concludes with a discussion on future work.

\pagebreak

\section{Background}\label{SectionBackground}
In this section we provide some background on \setlog and Dubois and Weppe's formalization.

\subsection{\label{setlog}\setlog in a nutshell}\label{SectionSetlogNutshell}
We will show how \setlog works by providing simple examples expressible in the fragment approached in this paper.
\setlog is a publicly available CLP language and solver implemented in Prolog \cite{setlog,DBLP:journals/tplp/CristiaCR25}
It inherits many Prolog features while extends it by turning sets and set operators into first-class elements.
Users can ask \setlog to decide the satisfiability of set formulas, as follows:
\begin{verbatim}
{log}=> {X,Y} = {Z}.
\end{verbatim}
In this case \verb+X+, \verb+Y+ and \verb+Z+ are variables because are words beginning with a capital letter.
Hence, \setlog returns \verb+Y = X, Z = X+ meaning that the formula is satisfiable if \verb+X+ takes any value provided \verb+Y+ and \verb+Z+ take the same value.
The sets involved in this formula are said to be \emph{underspecified} or \emph{open} because they contain variables.
However, if asked to solve:
\begin{verbatim}
{log}=> {a,b} = {Z}.
\end{verbatim}
it returns \verb+false+ meaning the formula is unsatisfiable, as now \verb+a+ and \verb+b+ are constants. 
Sets can underspecify not only a given number of elements but a whole subset by using the \emph{extensional set constructor}:
\begin{verbatim}
{log}=> {X / S} = {A,B,C}.
\end{verbatim}
where \verb+S+ is forced to be a set because \verb+{X / S}+ is interpreted as $\{X\} \cup S$.
In this case \setlog can interactively return 14 solutions, for instance: \verb+S = {B,C}, A = X+.

Of course users can enter formulas involving any of the primitive constraints mentioned in the introduction, as follows:
\begin{verbatim}
{log}=> {X / S} = {A,B,C} & B nin S & A neq C.
\end{verbatim}
where \verb+&+ stands for conjunction, \verb+nin+ for $\notin$ and \verb+neq+ for $\neq$.
In this case there are only 3 solutions.

\subsection{Departing from Dubois and Weppe's formalization}
The starting point of our work is the \Coq{} formalization by Dubois and Weppe~\cite{DuboisWeppe} of the term and constraint algebra, as well as the rewriting rules used in the resolution of set constraints of \setlog{}. This formalization is based on the resolution process introduced by Dovier et al.~\cite{dovier2000sets}, where terms are constructed from a denumerable set of variables $\VSet$ and a set of function symbols $\FSet$ including $\emptyset$ and the binary set constructor $\{\cdot \mid \cdot \}$, with $\{x \mid y \}$ representing $\{ x \} \cup y$. 
We next briefly recall Dubois and Weppe's formalization making explicit the main modifications we have introduced.

To formalize in \Coq{} the framework above, its algebraic components are encoded as inductive types \cite{DuboisWeppe}.
More precisely, terms are represented by the following datatype, where the abstract constructor $\{\cdot \mid \cdot \}$ is encoded by the concrete constructor \C{SetC}, and the constructor \C{OTerm} is used to encode constant and function terms.
\begin{lstlisting}
Inductive |*term*| : Set :=
| Var: log_variable $\rightarrow$ term
| SetC: term $\rightarrow$ term $\rightarrow$ term
| OTerm: symbol $\rightarrow$ list term $\rightarrow$ term
| EmptySet: term.
\end{lstlisting}
To align the formalization with standard paper notation, the syntax \C${{t1 | t2}}$ is defined as notation for \C{SetC t1 t2}. 

In~\cite{DuboisWeppe}, the type of variables is any arbitrary type equipped with a decidable equality.
Since the set of variables considered in~\cite{dovier2000sets} is denumerable, we use a representation based on natural numbers:
\begin{lstlisting}
Inductive log_variable : Set :=
| LogV : nat -> log_variable.
\end{lstlisting}
This representation provides a convenient way of manipulating variables.
In particular, it allows us to define fresh variables, which is required in some rewriting rules, as we will see below.
We use the same approach for function symbols, but any type equipped with a decidable equality would suffice.

As in~\cite{DuboisWeppe}, we consider that the atomic formulas are built from terms and the predicate symbols in $\CSet \defs \{ =, \in, \mathbf{set} \}$, where \(\mathbf{set}\) is a unary predicate used for sort checking. A \emph{constraint} is a conjunction of \emph{primitive constraints}, i.e., atomic formulas and their negations, with the exception of negations of the form \(\neg \mathbf{set}(\cdot)\). In~\cite{DuboisWeppe}, these primitive constraints are formalized by means of the following inductive datatype:
\begin{lstlisting}
Inductive |*primitiveConstraint*| : Type :=
| Eq: term $\rightarrow$ term $\rightarrow$ primitiveConstraint
| Neq: term $\rightarrow$ term $\rightarrow$ primitiveConstraint
| Mem: term $\rightarrow$ term $\rightarrow$ primitiveConstraint
| Nmem: term $\rightarrow$ term $\rightarrow$ primitiveConstraint
| FalseC: primitiveConstraint
| IsSet: term $\rightarrow$ primitiveConstraint.
\end{lstlisting}
The \Coq{} formalization of Dubois and Weppe introduces the additional primitive constraint \C{FalseC}, which is not present in~\cite{dovier2000sets}. It is used to represent a failed resolution. In the \Coq{} code, the equality primitive constraint \C{Eq t1 t2} (resp. disequality primitive constraint \C{Neq t1 t2}) is written \C{t1 == t2} (resp. \C{t1 \== t2}), the membership primitive constraint \C{Mem x t} (resp. non-membership primitive constraint \C{Nmem x t}) is written \C{x :s t} (resp. \C{x \:s t}), and \C{IsSet t} is used to represent the sort constraint \(\mathbf{set}\) \C{t}.

Syntactically, a constraint is represented as a list of primitive constraints, interpreted as their conjunction.
\begin{lstlisting}
Definition |*constraint*| := list primitiveConstraint.
\end{lstlisting}

The formalization of the term and constraint algebra, as well as some of their properties, can be found in the file \C{terms_constraints.v} of the \Coq{} project.

In~\cite{dovier2000sets}, given a constraint \C{c}, one of its primitive constraints is said to be in \emph{solved form} if it has one of the following forms:
\begin{enumerate}[label=(\alph*), ref=(\alph*)]
\item[-] \C{(Var v) == t}, where \C{Var v} does not occur in the term \C{t} or in the remainder of \C{c}.
\item[-] \C{(Var v) \== t}, where \C{Var v} does not occur in the term \C{t}.
\item[-] \C{t \:s (Var v)}, where \C{Var v} does not occur in the term \C{t}.
\item[-] \C{IsSet (Var v)}.
\end{enumerate}
Besides, a constraint is said to be in \emph{solved form} if it is either empty (interpreted as \texttt{true}) or all of its primitive constraints are in solved form. Solved forms are the intended outcomes of the rewriting process of~\cite{dovier2000sets}, since they correspond to constraints for which no further rewriting is required. 

The constraint solver of Dovier et al.~\cite{dovier2000sets} is a nondeterministic procedure that transforms a given constraint into \C{false}, \C{error}, or a constraint in solved form. More precisely, the solver consists of several rewriting procedures, one for each kind of primitive constraint, with each procedure defined by a collection of rewriting rules specifying how a primitive constraint that is not yet in solved form may be rewritten. 

Primitive constraints of the form \C{(Var v) == t}, where \C{Var v} does not occur in \C{t}, receive a special treatment in~\cite{DuboisWeppe}.
Since such primitive constraints lead to the elimination of \C{Var v} from the remaining constraint (see rule (5) of the equality rewriting procedure in Figure~3 of~\cite{dovier2000sets}), Dubois and Weppe isolate these constraints by introducing the notion of \emph{problem}, which is a pair of constraints.
This is a strategy used in first-order unification methods (e.g., Color~\cite{blanqui2011color} and Coccinelle~\cite{contejean2008coccinelle}).
The first component of a problem, called the \emph{solved part}, collects the special primitive constraints mentioned above, while the second component, called the \emph{unsolved part}, contains the remaining primitive constraints. 
Thus, when the resolution begins, the solved part is empty.
When the rewriting process is complete (i.e., when no more rules can be applied), the unsolved part either contains \C{FalseC}, indicating that a dead-end has been reached (either \C{false} or \C{error} in the constraint solver of~\cite{dovier2000sets}), or is in solved form. 

In the formalization presented in this paper, we do not explicitly maintain the distinction between solved and unsolved parts. Instead, the state of the rewriting process is represented directly by a single constraint. This representation allows both the rewriting relation and its semantics to be defined directly on constraints. 
This change in representation requires one adjustment to the rewriting rules. 
In the formalization of Dubois and Weppe, eliminating from the unsolved part a primitive constraint of the form \C{(Var v) == t}, where \C{Var v} does not occur in \C{t}, prevents the corresponding rewriting rule from being applied to that primitive constraint again. Since our formalization does not explicitly separate solved and unsolved parts, this effect has to be captured by the rewriting relation itself.
We therefore add the condition that a primitive constraint of the form \C{(Var v) == t} can be rewritten only if it is not already in solved form, as required in~\cite{dovier2000sets}.

As in~\cite{DuboisWeppe}, in our \Coq{} formalization each rewriting procedure is represented as an inductively defined predicate whose constructors correspond to the individual rewriting rules. Unlike~\cite{DuboisWeppe}, however, these procedures transform a constraint into another rather than a problem into another. They share a common format (see for example the \C{stepMem} procedure below): first, the primitive constraint to be rewritten is identified within the given constraint by means of the auxiliary predicate:
\begin{lstlisting}
Inductive decompose: 
    primitiveConstraint -> constraint -> constraint -> constraint -> Prop :=
  | dec_hd : forall pc c, decompose pc (pc :: c) nil c
  | dec_tl : forall pc pc' c c1 c2,
             decompose pc c c1 c2 -> decompose pc (pc' :: c) (pc' :: c1) c2.
\end{lstlisting}
which separates a constraint into a prefix, the selected primitive constraint, and a suffix (more precisely, \C{decompose pc c c1 c2} amounts to the fact that \C{c} can be decomposed as \C{c1++[pc]++c2}). Next, the required conditions are stated (if any). Finally, the new constraint is defined. Sometimes (e.g., in \C{stepMem2_2} of \C{stepMem}), the new constraint is defined by replacing the considered primitive constraint  by other primitive constraints. At other times (e.g., in \C{stepMem1} of \C{stepMem}), when a contradiction is found, \C{[FalseC]} is defined as the new constraint, thereby terminating the rewriting process. The last rule (corresponding to the constructor \C{stepMem3}) also illustrates that a rewriting step may introduce fresh variables (\C{w} in the case of \C{stepMem3}) and generate more than one primitive constraint. 
\begin{lstlisting}
Inductive |*stepMem*| : constraint $\rightarrow$ constraint $\rightarrow$ Prop :=
| stepMem1 : forall t c c1 c2,
    decompose (t :s EmptySet) c c1 c2 $\rightarrow$ stepMem c [FalseC]
| stepMem2_1: forall t t1 t2 c c1 c2, 
    decompose (t :s {{t1 | t2}}) c c1 c2 $\rightarrow$ stepMem c ((t == t1)::(c1++c2))
| stepMem2_2: forall t t1 t2 c c1 c2,
    decompose (t :s {{t1 | t2}}) c c1 c2 $\rightarrow$ stepMem c ((t :s t2)::(c1++c2))
| stepMem3: forall t v w c c1 c2,
    decompose (t :s (Var v)) c c1 c2 $\rightarrow$ w<>v $\rightarrow$ isFreshC w c $\rightarrow$ isFreshT w t $\rightarrow$ 
      stepMem c ((c1++c2)++[(Var v) == {{t |Var w}}; IsSet (Var w)]).
\end{lstlisting}

In~\cite{DuboisWeppe}, the predicates associated with the individual rewriting procedures are subsequently combined into a single predicate named \C{step}. This predicate represents a resolution step obtained by applying one of these procedures. We follow the same approach, but applied to constraints instead of problems:
\begin{lstlisting}
Inductive |*step*| : constraint $\rightarrow$ constraint $\rightarrow$ Prop := 
| step1 : forall c c', stepEq c c' $\rightarrow$ step c c'   
| step2 : forall c c', stepMem c c' $\rightarrow$ step c c'
| step3 : forall c c', stepNeq c c' $\rightarrow$ step c c'
| step4 : forall c c', stepNmem c c' $\rightarrow$ step c c'
| step5 : forall c c', stepSC c c' $\rightarrow$ step c c'.
\end{lstlisting}

To reason about sequences of consecutive rewritings, the reflexive transitive closure of \lstinline!step! is introduced by means of the \C{clos_refl_trans} predicate from the \Coq{} standard library:
\begin{lstlisting}
Definition |*stepStar*| := clos_refl_trans _ step.
\end{lstlisting}
Since \C{step} is a nondeterministic relation, the reflexive transitive closure \C{stepStar} naturally represents every possible execution of the solver: each execution corresponds to a path in the graph induced by \C{step}. 
For instance, in the case of the last example of Section \ref{setlog}, for each of the three distinct solutions, this induced graph contains at least one path corresponding to the execution that leads to the solution (however, note that it may also contain paths leading to \C{FalseC}).

The formalization of all the rewriting procedures and the definitions above can be found in the file \C{rewritings.v} of the \Coq{} project.

The remainder of this paper builds upon this formalization to establish the semantic correctness of the rewriting-based solver.

\section{Interpretation}\label{Sec_Inter} 

To establish the correctness of the set constraint solver, we first need to define the semantics of terms and constraints. This requires identifying terms that represent the same set expression modulo the standard extensional properties of sets. We first define an equivalence relation over terms that identifies set expressions differing only by these extensional properties. This equivalence is then used to define the interpretation of primitive constraints.

Following Dovier et al.~\cite{dovier2000sets}, the set constructor $\{\cdot\mid\cdot\}$ is interpreted modulo the absorption and left-commutativity axioms:
\begin{align*}
& \{x \mid \{ x \mid y \} \} = \{ x \mid y \} \\ 
& \{x \mid \{ y \mid z \} \} = \{y \mid \{ x \mid z \} \}
\end{align*}  

The relations \C{relAb_term} and \C{relCl_term} below capture elementary applications of the absorption and left-commutativity axioms, respectively. Both relations act only on the outermost set constructor.
\begin{lstlisting}
Definition |*relAb_term*| (t1 t2 : term) : Prop :=
  match t1 with
  | Var _ => t2 = t1
  | SetC t3 (SetC t4 t5) => match t2 with
                            | Var v => False
                            | SetC t6 t7 => (t3 = t4)/\(t3 = t6)/\(t5 = t7)
                            | OTerm _ _ => False
                            | EmptySet => False
                            end
  | SetC _ _ => t2 = t1
  | OTerm _ _ => t2 = t1
  | EmptySet => t2 = t1
  end.
\end{lstlisting}
\begin{lstlisting}
Definition |*relCl_term*| (t1 t2 : term) : Prop :=
  match t1 with
  | Var _ => t2 = t1
  | SetC t3 (SetC t4 t5) => match t2 with
                            | Var v => False
                            | SetC t6 (SetC t7 t8)=> (t3=t7)/\(t4=t6)/\(t5=t8)
                            | SetC t6 _ => t2 = t1
                            | OTerm s l => False
                            | EmptySet => False
                            end
  | SetC _ _ => t2 = t1
  | OTerm _ _ => t2 = t1
  | EmptySet => t2 = t1
  end.
\end{lstlisting}
We combine both elementary relations into a single relation named \C{relAbCl_term}:
\begin{lstlisting}
Definition |*relAbCl_term*| (t1 t2 : term) : Prop :=
  (t1 = t2) \/ (relAb_term t1 t2) \/ (relAb_term t2 t1) \/ (relCl_term t1 t2).
\end{lstlisting}
Note that to obtain a symmetric relation, we have to consider both \C{relAb_term t1 t2} and \C{relAb_term t2 t1}, because the relation \C{relAb_term} is not symmetric. Similarly, we add the disjunct \C{t1 = t2} to obtain a reflexive relation. 

The relation \C{relAbCl_term} is then lifted recursively to arbitrary terms by structural recursion. In particular, this relation is propagated through set constructors as well as ordinary function symbols:
\begin{lstlisting}  
Fixpoint rel_term (t1 t2 : term) : Prop :=
  match t1 with
  | Var _ => t2 = t1
  | SetC t3 t4 => match t2 with
                  | Var _ => False
                  | SetC t5 t6 => ((relAbCl_term t1 t2)\/
                                    ((t4=t6)/\(rel_term t3 t5))\/
                                      ((t3=t5)/\(rel_term t4 t6)))
                  | OTerm s l => False
                  | EmptySet => False
                  end
  | OTerm s1 l1 => match t2 with
                   | Var _ => False
                   | SetC t3 t4 => False
                   | OTerm s2 l2 => let rel_list :=
                     (fix rel_list (l1 l2 : list term) {struct l1} : Prop :=
                     match l1 with
                     | nil => match l2 with
                              | nil => True
                              | t::lt => False
                              end
                     | t::lt => match l2 with
                                | nil => False
                                | t'::lt'=> (rel_term t t')/\(rel_list lt lt')
                                end
                                    end) in
                        ((s1 = s2)/\(length l1=length l2)/\(rel_list l1 l2))
                    | EmptySet => False
                    end
  | EmptySet => t2 = t1
  end. 
  \end{lstlisting} 
The relation \C{rel_term} captures a single structural application of the left-commutativity and absorption axioms. Since it is reflexive and symmetric, its transitive closure is an equivalence relation and coincides with the smallest equivalence relation generated by these elementary transformations. Thus, we define:
\begin{lstlisting}
Definition |*clos_rel_term*| :=  clos_trans term rel_term.
\end{lstlisting}
which is an equivalence relation, as established by the following lemma:
\begin{lstlisting} 
Lemma |*equiv_clos_rel_term*| : Equivalence clos_rel_term.
\end{lstlisting} 
We use the following notation for term equivalence and its negation:
\begin{lstlisting}
Notation " x === y " := (clos_rel_term x y)
Notation " x =/= y " := (complement clos_rel_term x y)
\end{lstlisting}

The equivalence relation defined above provides the semantic interpretation of equality between terms. The semantic interpretation of membership is defined modulo term equivalence: a term belongs to a set whenever some element of that set is equivalent to the queried term. Based on this, we define the semantics of primitive constraints as follows:
\begin{lstlisting}
Definition |*interpretPC*| (pc : primitiveConstraint) :=
  match pc with
  | Eq t1 t2 => t1 === t2
  | Neq t1 t2 => t1 =/= t2
  | Mem t1 t2 => (setTerm t2) /\
                   (exists t, (t === t1) /\ (In t (listElements t2)))
  | Nmem t1 t2 => ~((setTerm t2) /\ 
                     (exists t, (t === t1) /\ (In t (listElements t2))))
  | FalseC => False
  | IsSet t => setTerm t
  end.
\end{lstlisting}  
which is naturally extended to constraints:
\begin{lstlisting}
Fixpoint |*interpretC*| (c : constraint) :=
  match c with
  | nil => True
  | pc::lpc => ((interpretPC pc) /\ (interpretC lpc))
  end.
\end{lstlisting}  
In the definition of \C{InterpretPC}, the predicate \C{setTerm} is defined as:
\begin{lstlisting}
Fixpoint |*setTerm*| (t : term) {struct t} : Prop :=
  match t with
  | Var v => False
  | SetC t1 t2 => setTerm t2
  | OTerm s l => False
  | EmptySet => True
  end.
\end{lstlisting}
and the function \C{listElements} as:
\begin{lstlisting}
Fixpoint |*listElements*| (t : term) : list term:=
  match t with
  | Var v => nil
  | SetC t1 t2 => t1 :: (listElements t2)
  | OTerm s l => nil
  | EmptySet => nil
  end.
\end{lstlisting}  
Note that, as expected from the interpretation of $\{t_1 \mid t_2\}$ as $\{t_1\} \cup t_2$, \C{setTerm} requires only the second argument of a \C{SetC} constructor to denote a set. The function \C{setTerm} was defined by Dubois and Weppe.

We show that the interpretation above satisfies the axiomatic first-order characterization of the hybrid set theory presented in~\cite{dovier2000sets}, and thus it provides a model of it.
For example, we prove the validity of the \emph{extensionality axiom}  \cite[axiom (E) of Figure~2]{dovier2000sets}, which states that membership is invariant under term equivalence: 
\begin{lstlisting}
Lemma |*axiomE*| t1 t2 :
  t1 === t2 -> 
    forall t, (interpretPC (t :s t1)) <-> (interpretPC (t :s t2)).
\end{lstlisting}
We also prove the validity of axiom (W) of~\cite[Figure~2]{dovier2000sets}, which states that the set constructor \C$SetC$ satisfies the desired interpretation:

\begin{lstlisting}
Lemma |*axiomW*| t1 t2 t3 :
  setTerm t3 ->
   (interpretPC (t1 :s (SetC t2 t3))) <-> (interpretPC (t1 :s t3)) \/ t1===t2.
\end{lstlisting}

Let us finally mention that lists of terms provide a convenient way of handling terms representing sets. This is why we defined analogs of the \Coq{} functions \C{incl} and \C{remove} by replacing the usual equality by the term equivalence relation \C{clos_rel_term}:  
\begin{lstlisting}
Definition |*incl_interpret*| (lt1 lt2 : list term) :=
  forall t1, In t1 lt1 -> (exists t2, t2 === t1 /\ In t2 lt2).
\end{lstlisting}  
\begin{lstlisting}
Fixpoint |*remove_interpret*| (t : term) (lt : list term) : list term :=
  match lt with
  | nil => nil
  | t' :: lt' => if (clos_rel_term_dec t t') then (remove_interpret t lt')
                    else t' :: (remove_interpret t lt')
  end.
\end{lstlisting} 
Note that, to define \C{remove_interpret}, it is first necessary to prove that the equivalence of two terms is decidable:
\begin{lstlisting}
Lemma |*clos_rel_term_dec*| :
  forall t1 t2 : term, {t1 === t2} + {~(t1 === t2)}.
\end{lstlisting} 
Establishing this result is challenging not only due to the fact that \C{clos_rel_term} is defined as a transitive closure. We prove decidability by well-founded induction on the \emph{size} of terms, provided by the \C{sizet} measure defined by Dubois and Weppe:
\begin{lstlisting}
Fixpoint |*sizet*| (t : term) : nat :=
  match t with
  | Var _ => 1
  | SetC t1 t2 => 1 + (sizet t1) + (sizet t2)
  | OTerm _ l => let size_list :=
        (fix size_list (l : list term) {struct l} : nat :=
           match l with
           | nil => 0
           | t :: lt => sizet t + size_list lt
           end) in
       1 + size_list l
  | EmptySet => 1
  end.
\end{lstlisting}
The primary difficulty in this proof arises from the fact that the equivalence of two terms of the form \C{SetC t1 t2} and \C{SetC t3 t4} cannot be expressed simply in terms of the term equivalence of their respective subterms \C{t1}, \C{t2}, \C{t3}, and \C{t4}. Consequently, establishing this decidability lemma requires proving several intricate technical results beforehand. 

Once the functions \C{incl_interpret} and \C{remove_interpret} are defined, we can prove useful properties, such as: 
\begin{lstlisting}
Lemma |*incl_interpret_listSetC_clos_rel_term*| t lt1 lt2 :
  (incl_interpret lt1 lt2) -> (incl_interpret lt2 lt1) ->
    (listSetC lt1 t) === (listSetC lt2 t).
\end{lstlisting} 
and    
\begin{lstlisting}    
Lemma |*axiom_Cl_listSetC*| t1 t2 lt :
  (exists t, In t lt /\ t === t2) ->
    (listSetC lt t1) === (listSetC (t2 :: (remove_interpret t2 lt)) t1).
\end{lstlisting}
where
\begin{lstlisting}
Fixpoint listSetC (lt : list term) (t : term) : term :=
  match lt with
  | nil => t
  | t' :: lt' => (SetC t' (listSetC lt' t))
  end.
\end{lstlisting}
is a function defined by Dubois and Weppe that builds the term obtained by inserting each term from the list \C{lt} into \C{t}. These kinds of properties are needed when considering the rewriting rules of some equality primitive constraints involving set terms (more precisely, rule (10) of Figure~3 of~\cite{dovier2000sets}). They also enable us to prove the converse implication in \C{Lemma axiomE}, assuming \C{t1} and \C{t2} are set terms (see \C{Lemma axiomEconverse} in the \Coq formalization). 

The formalization presented in this section is provided in the file \C{interpretation.v} of the \Coq{} project.
  
\section{Satisfiability}\label{Sec_Sat} 

Now that we have defined the semantics of constraints, we can define when a constraint is satisfied by a substitution and when it is satisfiable. A \emph{substitution} \C{sigma} is a list of pairs of the form \C{(v,t)}, where \C{v} is a variable and \C{t} is a term. It represents an assignment of terms to variables. Given a substitution \C{sigma} and a constraint \C{c}, the function \C{applySubstitutionToC sigma c} replaces variables occurring in \C{c} by terms according to \C{sigma}. In what follows, we will also use the function \C{listVarInC c}, which returns a list containing the variables occurring in the constraint \C{c}. Both \C{applySubstitutionToC} and \C{listVarInC} were defined by Dubois and Weppe.

We say that a substitution \C{sigma} satisfies a constraint \C{c} when, after applying \C{sigma} to \C{c}, the resulting constraint is semantically valid and contains no variables:
\begin{lstlisting}
Definition |*satisfies*| (sigma : substitution) (c : constraint) : Prop :=
  interpretC (applySubstitutionToC sigma c) /\ 
     listVarInC (applySubstitutionToC sigma c) = nil.
\end{lstlisting}
Note that the second conjunct requires the resulting constraint to be ground. Thus, although substitutions themselves are not typed, a substitution satisfying a constraint provides a ground interpretation of all variables occurring in that constraint.%
\footnote{Substitutions are not typed because \setlog is based on untyped first-order logic as is usual in the world of CLP and logic programming.}

A constraint is then defined to be satisfiable if it is satisfied by some substitution:
\begin{lstlisting}
Definition |*satisfiable*| (c : constraint) :=
  exists sigma, satisfies sigma c.
\end{lstlisting}
This formulation separates the two notions that are involved in the semantics. 
The predicate \C{satisfies} describes satisfaction by a particular substitution, whereas \C{satisfiable} expresses the existence of such a substitution.
This distinction will be useful when formalizing correctness properties. 

To check when a constraint is in solved form, we define the predicate \C{isInSFC} as follows:
\begin{lstlisting}
Definition |*isInSFC*| (c : constraint) :=
  forall pc, In pc c -> isInSFPC pc c.
\end{lstlisting}
where
\begin{lstlisting}
Definition |*isInSFPC*| (pc : primitiveConstraint) (c : constraint) :=
  match pc with
  | (Var v) == t => (~(occurCheck v t)) /\ 
                    (~(occurCheckC v (remove eq_primc_dec pc c)))
  | (Var v) \== t => ~(occurCheck v t)
  | t \:s (Var v) => ~(occurCheck v t)
  | IsSet (Var v) => True
  | _ => False
  end.
\end{lstlisting}
Here, \C{occurCheck v t} (resp. \C{occurCheckC v c}) is a function defined by Dubois and Weppe which returns \C{True} if the variable \C{Var v} occurs in the term \C{t} (resp. in the constraint \C{c}) and \C{False} otherwise. Thus, when the primitive constraint \C{pc} is of the form \C{(Var v) == t} in the definition above, the first condition prevents \C{Var v} from occurring in \C{t}, while the second prevents \C{Var v} from occurring in the remaining primitive constraints of \C{c}. The latter is checked after removing the primitive constraint \C{(Var v) == t} from \C{c}. The remaining cases correspond to the other forms of primitive constraints allowed in solved form, as described in Section~\ref{SectionBackground}.

With these definitions, we formally prove a \Coq{} version of Theorem~9.4 of~\cite{dovier2000sets}, which states that any constraint in solved form is satisfiable:
\begin{lstlisting}
Theorem |*satisfiability*| (c : constraint) :
  isInSFC c -> satisfiable c.
\end{lstlisting}
This can be found in the file \C{satisfiability.v} of the \Coq{} project. The first result in this file is the technical lemma \C{satisfiable_simple_sub}, which states that if a constraint is satisfiable, then there exists a successful substitution with no duplicates or redundant variables.

The proof of the theorem above follows the idea provided in~\cite{dovier2000sets}, which is based on the fact that, if a constraint \C{c} is in solved form, then a successful valuation of the variables occurring in \C{c}, and hence a substitution witnessing \C{satisfiable c}, can be constructed in a very particular way. 
More precisely, the variables that do not occur on the left-hand side of equality primitive constraints in \C{c} can be assigned values of the form $\underbrace{\{\cdots \{ }_{n} \emptyset \}\cdots \}$, for some $n\in\mathbb{N}$, which in \Coq{} are represented as:
\begin{lstlisting}
Fixpoint |*EmptysetNi*| (n : nat) :=
  match n with
  | O => EmptySet
  | S n' => SetC (EmptysetNi n') EmptySet
  end.
\end{lstlisting}
The values of the remaining variables, namely those occurring on the left-hand side of equality primitive constraints, are then determined by these assignments and the corresponding equality primitive constraints.

The list of variables that occur on the left-hand side of equality primitive constraints in \C{c} is computed by the function:
\begin{lstlisting}
Fixpoint |*listVarInEqLHS*| (c : constraint) : list log_variable :=
  match c with
  | nil => nil
  | (Var v == t) :: lpc => v :: (listVarInEqLHS lpc)
  | _ :: lpc => (listVarInEqLHS lpc)
  end.
\end{lstlisting}

To explain in more detail the idea behind the proof, in the first place consider the variables occurring in \C{listVarInEqLHS c}. For each such variable \C{v}, there is a primitive constraint of the form \C{Var v == t} in \C{c}. Since \C{c} is in solved form, no variable occurring in \C{t} can itself occur in \C{listVarInEqLHS c}. Consequently, once values have been assigned to the variables not occurring in \C{listVarInEqLHS c}, the value of \C{v} can be obtained by applying those assignments to \C{t}. 

It therefore remains to assign values to the variables that do not occur in \C{listVarInEqLHS c}.
Assume that these variables are \C{v}$_i$, for $i=1,\ldots,m$. 
Following~\cite{dovier2000sets}, we assign to each \C{v}$_i$ a nested set \C{EmptysetNi n}$_i$, for $i=1,\ldots,m$.
The values \C{n}$_i$ must be chosen so that the resulting assignments satisfy all disequality and non-membership primitive constraints in \C{c} (note that, by the discussion above, these kinds of primitive constraints in \C{c} are the only ones that need to be satisfied because \C{c} is in solved form and assigning to a variable \C{v} a term of the form \C{EmptysetNi n} clearly satisfies the primitive constraint \C{IsSet (Var v)}). This gives rise to the following conditions:
\begin{align*}
& \CM{n}_i \neq \CM{n}_j + \CM{n} \; \; \; \; \; \; \; \text{ if } \CM{Var v}_i ~ \CM{/== t} \text{ occurs in } \CM{c} \text{ and } \CM{n} \text{ in } \CM{depthsT (Var v}_j\CM{) t} \\
& \CM{n}_i \neq \CM{n} \; \; \; \; \; \; \; \; \; \; \; \; \; \; \; \text{ if } \CM{Var v}_i ~ \CM{/== t} \text{ occurs in } \CM{c} \text{ and } \CM{t} = \CM{EmptysetNi n} \\
& \CM{n}_i \neq \CM{n}_j + \CM{n} + 1  \; \text{ if } \CM{t /:s (Var v}_i\CM{)} \text{ occurs  in } \CM{c} \text{ and } \CM{n} \text{ in } \CM{depthsT (Var v}_j\CM{) t} \\
& \CM{n}_i \neq \CM{n} + 1  \; \; \; \; \; \; \; \; \; \text{ if } \CM{t /:s (Var v}_i\CM{)} \text{ occurs in } \CM{c} \text{ and } \CM{t} = \CM{EmptysetNi n}
\end{align*}
where the function
\begin{lstlisting}
Fixpoint |*depthsT*| (v : log_variable) (t : term) : list nat :=
  match t with
  | Var (LogV n) => match v with
                   |LogV n' => if (n = n') then (0 :: nil) else nil
                   end
  | SetC t' EmptySet => map S (depthsT v t')
  | SetC t' t'' => (map S (depthsT v t')) ++ (depthsT v t'')
  | OTerm _ l => let depthsT_list :=
    (fix depthsT_list (v: log_variable) (l: list term) {struct l}: list nat :=
           match l with
           | nil => nil
           | t :: lt => (depthsT v t) ++ (depthsT_list v lt)
           end) in
       (map S (depthsT_list v l))
  | _ => nil
  end.
\end{lstlisting}
returns a list containing the \emph{depths} at which the variable \C{v} occurs in the term \C{t}.

To satisfy the conditions above simultaneously, we define the value \C{n}$_i$ as $(i+1)N$, for $i=1,\ldots,m$, where $N$ is chosen sufficiently large.
More precisely, $N$ is chosen to be larger than the possible values of \C{n} in the disequalities above. A bound for these values can be obtained by means of \C{depthsT} and the following function:
\begin{lstlisting}
Fixpoint |*depth_EmptySet*| (t : term) : nat :=
  match t with
  | EmptySet => 0
  | SetC t1 t2 => Nat.max (S (depth_EmptySet t1)) (depth_EmptySet t2)
  | _ => 0
  end.
\end{lstlisting}
which computes a bound on the \emph{maximal depth} of \C{EmptySet} occurring in a term \C{t}.

Most of the machinery for implementing the construction above can be found in the files \C{list_variables.v}, \C{valuation.v} and \C{depths.v} of the \Coq{} project.

\section{Partial correctness}\label{Sec_correct} 

Before entering the rewriting process, \setlog{} calls a procedure called \C{set_infer}, see~\cite{dovier2000sets}. Its purpose is to determine which terms
in a constraint are required to represent sets. For each such term $t$, \C{set_infer} adds the primitive constraint $\mathbf{set } \; t$ to the constraint. We formalize this procedure as follows:
\begin{lstlisting}
Fixpoint |*set_infer*| (c : constraint) : constraint :=
  match c with
  | nil => nil
  | pc :: ct => (set_inferPC pc) ++ (set_infer ct)
  end.
\end{lstlisting}
where
\pagebreak
\begin{lstlisting}
Definition |*set_inferPC*| (pc : primitiveConstraint) : constraint :=
  match pc with
  | t1 == t2 => (find_set t1) ++ (find_set t2)
  | t1 \== t2 => (find_set t1) ++ (find_set t2)
  | t1 :s t2 => match t2 with
                | EmptySet => find_set t1 
                | SetC t3 t4 => (find_set t1) ++ (find_set t2)
                | _ => (find_set t1) ++ (find_set t2) ++ ((IsSet t2) :: nil)
                end
  | t1 \:s t2 => match t2 with
                 | EmptySet => find_set t1
                 | SetC t3 t4 => (find_set t1) ++ (find_set t2)
                 | _ => (find_set t1) ++ (find_set t2) ++ ((IsSet t2) :: nil)
                 end
  | IsSet t => (find_set t)
  | FalseC => nil
  end.
\end{lstlisting}
Within \C{set_inferPC}, the function \C{find_set t}  identifies subterms of the term \C{t} that are required to represent sets according to the syntactic structure of \C{t} and generates the corresponding \C{IsSet} primitive constraints:
\begin{lstlisting}
Fixpoint |*find_set*| (t : term) : constraint :=
  match t with
  | Var _ => nil
  | SetC t1 t2 =>
     match t2 with
     | SetC _ _ => (find_set t1) ++ (find_set t2)
     | EmptySet => (find_set t1)
     | _ => (find_set t1) ++ (find_set t2) ++ (IsSet t2) :: nil
     end
  | OTerm _ l => let find_setList :=
     (fix find_setList (l: list term) {struct l} : constraint :=
       match l with
       | nil => nil
       | t :: lt => (find_set t) ++ (find_setList lt)
     end) in
     find_setList l
  | EmptySet => nil
  end.
\end{lstlisting}

The procedure \C{set_infer} makes explicit sort information that is implicit in the syntactic structure of a constraint. To state its semantic correctness, we first formalize what it means for a substitution to respect the sorts imposed by a constraint. 

Recall that substitutions in our formalization are not typed: a variable is simply an element of \C{log_variable}, and no sort is associated with it in the datatype. Instead, sort information can be expressed as a property of a substitution with respect to a term. For a substitution \C{sigma} and a term \C{t}, \C{respectsSorts sigma t} requires all set constraints induced by the structure of \C{t} to be satisfied after applying \C{sigma}. In particular, in the case of a term of the form \C{SetC t1 t2}, the term obtained by applying \C{sigma} to \C{t2} must denote a set:
\begin{lstlisting}
Fixpoint |*respectsSorts*| (sigma : substitution) (t : term) : Prop :=
  match t with
  | Var _ => True
  | SetC t1 t2 =>  respectsSorts sigma t1 /\
      respectsSorts sigma t2 /\ setTerm (applySubstitution sigma t2)
  | OTerm _ l => let respectsSortsList :=
       (fix respectsSortsList sigma l {struct l} : Prop :=
          match l with
          | nil => True
          | t :: lt => 
                respectsSorts sigma t /\ respectsSortsList sigma lt
       end) in
           respectsSortsList sigma l
  | EmptySet => True
  end.
\end{lstlisting}
This predicate is extended to constraints by requiring the substitution to respect the sort requirements associated with each primitive constraint:
\begin{lstlisting}
Fixpoint |*respectsSortsC*| (sigma : substitution) (c : constraint) : Prop :=
  match c with
  | nil => True
  | pc :: ct => (respectsSortsPC sigma pc) /\ (respectsSortsC sigma ct)
  end.
\end{lstlisting}
where
\begin{lstlisting}
Definition |*respectsSortsPC*| sigma (pc : primitiveConstraint) : Prop :=
  match pc with
  | t1 == t2 => respectsSorts sigma t1 /\ respectsSorts sigma t2
  | t1 \== t2 => respectsSorts sigma t1 /\ respectsSorts sigma t2
  | t1 :s t2 => respectsSorts sigma t1 /\ respectsSorts sigma t2 /\
                  setTerm (applySubstitution sigma t2)
  | t1 \:s t2 => respectsSorts sigma t1 /\ respectsSorts sigma t2 /\
                   setTerm (applySubstitution sigma t2)
  | IsSet t => respectsSorts sigma t /\ setTerm (applySubstitution sigma t)
  | FalseC => True
  end.
\end{lstlisting}
Thus, \C{respectsSortsC} provides the formal counterpart of the requirement in~\cite{dovier2000sets} that a valuation ``respects the sorts''. Notice that this does not make the valuation, or the underlying variables, typed. Rather, the sort requirements are represented explicitly as a predicate relating a substitution to the constraint.

The connection between these sort requirements and the information generated by the procedure \C{set_infer} is established in two steps. First, we prove that whenever a substitution respects the sort requirements induced by a term, it satisfies all the \C{IsSet} constraints generated by \C{find_set}:
\begin{lstlisting}
Lemma |*respectsSorts_find_set*| sigma t :
  respectsSorts sigma t ->
    interpretC (applySubstitutionToC sigma (find_set t)).
\end{lstlisting}

We then extend this property from terms to constraints:
\begin{lstlisting}
Lemma |*set_infer_sound*| sigma c :
  respectsSortsC sigma c ->
    interpretC (applySubstitutionToC sigma (set_infer c)).
\end{lstlisting}
Hence, for every substitution that respects the sorts of a constraint, the additional primitive constraints generated by \C{set_infer} are satisfied.

The previous result gives the semantic justification for adding the constraints generated by \C{set_infer}. To state the corresponding preservation property, recall that the conjunction of constraints is represented by list concatenation in our formalization. Thus, if \C{c'} denotes the constraint generated by \C{set_infer} from \C{c}, then the conjuction of \C{c} and \C{c'} is represented by \C{c ++ set_infer c}.
Hence, we prove the following result:
\begin{lstlisting}
Lemma |*set_infer_equiv*| sigma c :
  respectsSortsC sigma c ->
    satisfies sigma c <-> satisfies sigma (c ++ set_infer c).
\end{lstlisting}
This is our formal counterpart of Lemma~14.5 of~\cite{dovier2000sets}. It states that, for every substitution that respects the sorts imposed by \C{c}, making those requirements explicit by means of \C{set_infer} does not change satisfaction. The groundness condition included in \C{satisfies} is preserved because \C{set_infer} does not introduce variables that are not already present in the original constraint.

In~\cite{dovier2000sets}, a constraint \C{c} is said to be \emph{sort-complete} if \C{set_infer c} produces only already known information. More precisely, a constraint \C{c} is sort-complete when all the primitive constraints inferred by \C{set_infer c} are already present in \C{c}. This is formalized as follows: 
\begin{lstlisting}
Definition |*sort_complete*| (c : constraint) :=
  incl (set_infer c) c.
\end{lstlisting}

A first result needed to establish the semantic correctness of the rewriting process is that sort completeness is preserved by rewriting, as stated in the last part of Lemma~14.7 of~\cite{dovier2000sets}:
\begin{lstlisting}
Theorem |*sort_completeness_preservation*| c1 c2 :
  stepStar c1 c2 -> sort_complete c1 ->
    sort_complete c2.
\end{lstlisting}
The results presented so far in this section, together with the properties of the procedures \C{find_set} and \C{set_infer} required for their proofs and for the correctness results below, are given in the file \C{sort_complete.v} of the \Coq{} project.

We can now present the main results establishing the semantic correctness of the formalized rewriting process. First, we prove the soundness of the rewriting process with respect to satisfiability, that is, we show that if we start the rewriting process from a sort-complete constraint which can be rewritten to a satisfiable constraint, then the initial constraint has to be satisfiable. 

\begin{lstlisting}
Theorem |*soundness*| c1 c2 :
  stepStar c1 c2 -> sort_complete c1 -> satisfiable c2 -> 
    satisfiable c1.
\end{lstlisting}
As it is usual in \Coq{}, the proof reduces to showing that the same property is satisfied by a one-step rewrite, i.e., replacing \C{stepStar} by the \C{step} relation in the statement above, while the proof of the latter requires that the effect of each individual rewriting rule has to be considered. The most difficult case is the one involving a substitution, i.e., rule (5) of the equality rewriting procedure (Figure~3 of~\cite{dovier2000sets}). A depth machinery similar to the one used to prove the satisfiability result of Section~\ref{Sec_Sat} it is useful here since it allows us to prove that some primitive constraints are satisfied under some conditions. For instance, we have the following result:
\begin{lstlisting}
Lemma |*interpret_nmem*| v t sigma :
  occurCheck v t ->
    (interpretPC (applySubstitutionToPC sigma (t \:s Var v))). 
\end{lstlisting}
The proof is by contradiction, because by setting \C{t1 = applySubstitution sigma t} and \C{t2 = applySubstitution sigma (Var v)}, it can be shown that \C{occurCheck v t} implies \C{depth_max t2 <= depth_max t1}, while the negation of the conclusion of the lemma above can be shown to imply \C{depth_max t1 < depth_max t2}, where

\begin{lstlisting}
Fixpoint |*depth_max*| (t : term) : nat :=
  match t with
  | Var _ => 0
  | SetC t1 t2 => Nat.max (S (depth_max t1)) (depth_max t2)
  | OTerm _ l => let depth_max_list :=
        (fix depth_max_list (l : list term) {struct l} : nat :=
           match l with
           | nil => 0
           | t :: lt => Nat.max (depth_max t) (depth_max_list lt)
           end) in
       S (depth_max_list l)
  | EmptySet => 0
  end.
\end{lstlisting}
is a function returning the \emph{maximal depth} of a term \C{t}.

Second, we prove a satisfiability preservation property.  Specifically, we show that if a sort-complete and satisfiable constraint is not in solved form, then there exists a one-step rewrite that yields another satisfiable constraint. Note that, assuming the termination of the rewriting process (i.e., that a constraint cannot be rewritten indefinitely), this result implies the completeness of the solver since termination guarantees that a solved form will always be reached during the backtracking process. 
\begin{lstlisting}
Theorem |*satisfiability_preservation*| c1 :
  (exists pc, In pc c1 /\ ~ (isInSFPC pc c1)) ->
    sort_complete c1 -> satisfiable c1 ->
      exists c2, step c1 c2 /\ satisfiable c2.
\end{lstlisting} 

The proofs of these theorems, which essentially provide a \Coq{} version of Lemma~14.7 of~\cite{dovier2000sets}, are provided in the file \C{correctness.v} of the \Coq{} project (the depth machinery is in the file \C{depths.v} and \C{Lemma interpret_nmem} in the file \C{interpretation.v}).      

Finally, it is worth mentioning that the proof of the soundness theorem relies on a natural argument: if a substitution satisfies constraint \C{c2}, then its \emph{restriction} to the variables in \C{c1} satisfies \C{c1}. Analogously, the proof of the satisfiability preservation theorem follows a dual reasoning: if a substitution satisfies \C{c1}, it can be \emph{extended} to satisfy \C{c2} (meaning that ground terms can be assigned to any new variables appearing in \C{c2}).
Consequently, rewrite rules preserve the set of solutions of the input constraint, a property sometimes referred to as \emph{equisatisfiability}.

\section{Conclusion}\label{sec13}

In this paper, we have presented a mechanized formalization in \Coq of the core rewriting system for the base fragment of the \setlog set constraint solver.
This fragment covers finite, unbounded, underspecified, hybrid sets.
Building upon and refining prior formalization efforts to more faithfully mirror the actual solver's operational semantics, we established the mathematical soundness and partial correctness of \setlog's set-unification rules.
Specifically, we formalized set term equivalence modulo absorption and left-commutativity, then we proved that all constraints in solved form are satisfiable, and showed that the rewriting rules preserve the set of solutions.
The resulting \Coq development spans over 23,600 lines of code across 420 lemmas and 4 theorems without any admitted results.

As future work, we aim to formalize the proof of termination of the rewriting system, which is not only of a completely different nature w.r.t. the proofs included in this paper, but it is also considerably more complex.
Unlike the correctness results, whose formalization mainly involves establishing the preservation of the relevant semantic properties by the rewriting rules, the termination proof requires to develop sophisticated well-founded measures, including multiset orderings, to account for the complex interactions among the rewriting procedures.
In this regard, it is worth noting that lack of termination is less risky than errors leading to unsound results. 
In another line of work, we aim to extend this mechanization to encompass other set constraints covered by Dovier et al. \cite{dovier2000sets}, such as union and disjointness---which would prove the correctness of the Boolean algebra of sets supported by \setlog.


\end{document}